\documentclass[10pt]{article}
\usepackage{graphicx}
\usepackage[dvipsnames]{xcolor}
\colorlet{revisioncolour}{red!80!black}

\usepackage{geometry}
\usepackage{amsthm,amsmath,amssymb,hyperref}
\hypersetup{hidelinks} % Reserve coloured text for the revisions.
\newtheorem{theorem}{Theorem}

\usepackage[backend=biber,url=false,style=numeric,maxbibnames=99]{biblatex}
\title{{ Two-dimensional  magnetic geodesic flows  that are superintegrable with
polynomial in momenta integrals are trivial}}
\author{V.\,S.\,Matveev\footnote{\raggedright 
Institut f\"ur Mathematik, Friedrich Schiller Universit\"at Jena,
07737 Jena,  Germany \ \quad ORCID: 0000-0002-2237-1422 \ \ \quad {\tt  vladimir.matveev@uni-jena.de}}, G.\,P.\,Palshin\footnote{\raggedright School of Mathematics and Statistics, University of Sydney, Australia \ \ \quad {\tt gleb.palshin@sydney.edu.au}}, S.\,Scapucci\footnote{\raggedright 
Institut f\"ur Mathematik, Friedrich Schiller Universit\"at Jena,
07737 Jena,  Germany \  \ \quad {\tt  serena.scapucci@uni-jena.de}}   }
\date{}
\begin{document}
\maketitle
\begin{abstract}
We prove that if the magnetic geodesic flow of a 
Riemannian or Lorentzian metric on a  surface admits two first integrals polynomial
in momenta  which, together with the
Hamiltonian, are functionally independent, then the magnetic form is identically zero or the  metric has
constant Gaussian curvature and the magnetic form is a constant multiple of the metric volume form.

 We also present an example of a magnetic geodesic flow
with nonconstant Gaussian curvature admitting additional
nonpolynomial first integrals and nonclosed trajectories.

\end{abstract}
\section{Introduction}

Let $g$ be a  (pseudo-)Riemannian metric on a connected oriented surface $M$ and let $B$ be a  (magnetic) $2$-form on $M$. The corresponding magnetic geodesic flow is the
Hamiltonian flow of
\[
H=\frac12 g^{ij}(q)p_ip_j,
\]
with respect to the twisted symplectic structure
$\omega=\omega_{\mathrm{can}}+\pi^*B$ on $T^*M$,
where $\pi:T^*M\to M$ is the natural projection.
Here $\boldsymbol{q}=(q^1,q^2)$ denotes positively oriented local coordinates on $M$
and $\boldsymbol{p}=(p_1,p_2)$ denotes the conjugate momenta.

Since $M$ is two-dimensional, we can write $B=b\,dA_g$, where $dA_g= \sqrt{|\det(g)|}\, dq^1\wedge dq^2  $ is the metric volume form and $b=b(\boldsymbol{q})$ is a  function. We assume that $B$ is not identically zero.

We call the magnetic geodesic flow {\it polynomially superintegrable} if it admits two first integrals $F,G$, polynomial in momenta (the coefficients may depend on the position), 
such that $H,F,G$ are functionally independent on a dense open subset of $T^*M$.   We assume that the coefficients of the integrals are at least $C^3$-smooth.
Note though that if the same function
$F$, polynomial in the momenta of degree  $N$, 
is a first integral on $\lfloor N/2\rfloor+1$ distinct
 nonzero energy levels, then it is  a polynomial integral on the whole cotangent bundle,  see \cite[Lemma~2]{Agapov2020}
and the earlier estimate in \cite[Lemma~2]{AgapovValyuzhenich2019} (the proof works in our setting).

Our main result is the following.

\begin{theorem}\label{thm:main}
 Let $g$ and $B$ be of class $C^3$.
If the magnetic geodesic flow of $(g,B)$ is  locally polynomially superintegrable and $B\not\equiv0$, then $g$ has constant Gaussian curvature and $B$ is a nonzero constant multiple of $dA_g$.
Conversely, if these two conditions hold, the magnetic geodesic flow is locally polynomially superintegrable.
\end{theorem}

The result is local, the manifold is assumed to be connected. The converse statement, i.e., polynomial
superintegrability of magnetic geodesic flows for which $g$ has
constant curvature and $b$ is constant, is straightforward as the local flows of Killing vector fields of $g$
preserve the volume form and hence $B$.
The assumption $B\not\equiv 0$ is essential: there exist metrics
of nonconstant curvature whose  geodesic flows are
polynomially superintegrable. Classical local examples are
provided by the Darboux--Koenigs metrics, see, e.g.,
\cite{KalninsKressMiller2018}.  Examples  defined globally on the two-sphere
are given in \cite{MatveevShevchishin2011, DullinMatveevPalshinScapucci2026}.

Theorem~\ref{thm:main} follows from Theorem~\ref{thm:formal} below, in which
we replace polynomials in the momenta by formal power series.

By a \emph{$C^3$ formal integral} we understand a real
formal power series $F$ in the momenta with coefficients of class $C^3$
on $U$ such that $\{H,F\}=0$ as a formal identity. We say that $F,G,H$
are \emph{formally independent} if the formal differential form
\[
dF\wedge dG\wedge dH
\]
does not vanish identically as a formal series on any nonempty open subset of $U$.
Here $d$ denotes differentiation with respect to both the position
and the momenta. For polynomials this condition is equivalent to functional
independence on a dense open subset of $T^*U$, since a polynomial
vanishing on an open subset of a fibre vanishes on the whole fibre.

\begin{theorem}\label{thm:formal}
Let $g$ and $B$ be of class $C^3$ and let $B\not\equiv0$. Suppose that
the magnetic geodesic
flow admits two $C^3$ formal integrals $F,G$ such that $F,G,H$ are
formally independent. Then $g$ has constant Gaussian curvature and $B$
is a nonzero constant multiple of $dA_g$.
\end{theorem}

In the Riemannian case, closely related rigidity questions have been studied from the viewpoint of periodic magnetic trajectories. Recall that the closedness of magnetic trajectories 
implies     superintegrability in the class of smooth functions,  see, e.g.,
\cite[\S~5, proof of Theorem~3]{BFIMZ2021}. 
E. Kudryavtseva and S. Podlipaev \cite{KudryavtsevaPodlipaev2021} showed that for a rotationally invariant magnetic system with nontrivial magnetic field, all sufficiently slow motions (with a speed bound that may depend on the base point) are periodic if and only if the metric has constant curvature and the magnetic function is constant.  L.~Asselle and C.~Lange \cite{AsselleLange2020} and 
L.~Asselle and G.~Benedetti \cite[Theorem~1.9]{AsselleBenedetti2022} proved that, on a closed oriented surface with nontrivial magnetic field, the Zoll property on a sequence of positive energy levels converging to zero implies constancy of both the Gaussian curvature and the magnetic function. 
In the setting of polynomial in momenta first integrals,  S. Agapov and M. Demina \cite[Theorem~4]{AgapovDemina2027}
proved a special case of Theorem~\ref{thm:main}, in which they additionally assumed that 
one integral  has degree one and the other has degree two. 

Our proof is different from the proofs in the above references 
and consists of two steps. First, we show that  the existence of two
formal integrals as in Theorem~\ref{thm:formal} implies that $b$ is constant.  In the second step, assuming that $b$ is a nonzero constant,
we show   by comparing coefficients  up to degree four in the momenta
in the equation $\{H,F\}=0$ that the Gaussian curvature must be constant. 

\section{Proof of Theorem \ref{thm:formal}}\label{sec:constant-b}

We start by showing that $b$ (such that $B = b \, dA_g$) is constant. We first give the proof in the Riemannian
case; in Lorentzian signature the same calculations apply in light-like
coordinates.
Let $U$ be a coordinate neighbourhood with positively oriented
complex isothermal coordinates $(z,\bar z)$, so that $g=2\lambda(z,\bar z)\,dz\,d\bar z$. We denote the corresponding momenta by $(p,\bar{p})$.
The Hamiltonian and the magnetic form are
\[
H=\frac{p\bar p}{\lambda(z,\bar{z})}, \qquad
B=ib(z,\bar z)\lambda(z,\bar{z})\,dz\wedge d\bar z.
\]

For any two  functions $f$ and $g$ on $T^*M$, the twisted Poisson bracket is
$$
    \{f,g\} = 
    - \left[
        \frac{\partial f}{\partial z}\frac{\partial g}{\partial p}
        -
        \frac{\partial f}{\partial p}\frac{\partial g}{\partial z}
    \right] - \left[
        \frac{\partial f}{\partial \bar{z}}\frac{\partial g}{\partial \bar{p}}
        -
        \frac{\partial f}{\partial \bar{p}}\frac{\partial g}{\partial \bar{z}}
    \right] + i b(z,\bar{z}) \lambda(z,\bar{z}) \left[
        \frac{\partial f}{\partial p}\frac{\partial g}{\partial \bar{p}}
        -
        \frac{\partial f}{\partial \bar{p}}\frac{\partial g}{\partial p}
    \right].
$$
The last term here is the perturbation of the standard Poisson bracket created by the magnetic field. Hence, for $F$ to be a first integral of the magnetic geodesic flow, the following bracket must vanish identically (with subindices indicating
the derivatives):
\begin{equation}\label{eq:poisson}
\{H,F\}=\frac{1}{\lambda}
\left(
\bar p F_z+p F_{\bar z}
+\frac{p\bar p}{\lambda}
(\lambda_z F_p+\lambda_{\bar z}F_{\bar p})
\right)
+ib(\bar p F_{\bar{p}}-p F_p).
\end{equation}

We will work in the subring of  $C^2(U,\mathbb C)[[p,\bar p]]$ consisting of real formal power series in the momenta, with $C^2$-smooth coefficients. ``Real''  means invariance under complex conjugation.
The argument  requires only $C^1$-smoothness of
$\lambda$, $b$ and the coefficients of the formal integrals in the
coordinates used in the proof. 

If $F_0$ is the zero-order term of a real formal integral $F$ and $\Phi$ is a $C^\infty$-smooth real function defined on an interval containing the range of $F_0$, the formal series
\begin{equation}\label{eq:formal_series}
 \Phi(F):=\sum_{k=0}^\infty
 \frac{\Phi^{(k)}(F_0)}{k!}(F-F_0)^k   
\end{equation}
is well defined, as  each homogeneous component involves only finitely many summands. At a fixed base point $(z,\bar{z})$, the derivatives $\Phi^{(k)}$ are ordinary derivatives of the given scalar function $\Phi$, evaluated at the number $F_0(z,\bar{z})$. The increment $(F-F_0)$ starts in degree one, so only summands with $k \leq m$ contribute to momentum degree $m$. By the chain rule, if $F$ is a formal integral, then $\Phi(F)$ is again a formal integral. For a polynomial in the momenta $F$, this is precisely the Taylor series in the momenta of the integral $\Phi(F)$ (which need not be polynomial in the momenta). 

Suppose, by contradiction, that $b$ is not constant. Then there exists a
nonempty connected coordinate neighbourhood $U$ on which $b\ne0$ and
$db\ne0$. Let
\[
 F=\sum_{i,j\geq0}f_{ij}(z, \bar z)p^i\bar p^j,\qquad
 G=\sum_{i,j\geq0}g_{ij}(z, \bar z)p^i\bar p^j
\]
be the two real formal integrals. From $\{H,F\}=0$, equating to zero the coefficients of $p$, $\bar p$ and
$p\bar p$ in \eqref{eq:poisson}, we obtain
\begin{equation}\label{eq:lowest_coefficients}
(f_{00})_{\bar z}=ib\lambda f_{10}, \qquad
(f_{00})_z=-ib\lambda f_{01}, \qquad
(\lambda f_{10})_z+(\lambda f_{01})_{\bar z}=0.
\end{equation} The first two equations imply that $f_{00}$ is of class $C^2$
even if we assume only $C^1$-smoothness of the coefficients.
The compatibility condition for the first two equations of \eqref{eq:lowest_coefficients} is
\[
(ib\lambda f_{10})_z+
(ib\lambda f_{01})_{\bar z}=0.
\]
Using the third equation of \eqref{eq:lowest_coefficients}, we obtain
$f_{10}b_z+f_{01}b_{\bar z}=0$ and, similarly, $g_{10}b_z+g_{01}b_{\bar z}=0$.

Since $db\neq 0$, the above equations imply that the linear parts of $F$ and $G$, i.e.\ $(f_{10},f_{01})$ and $(g_{10},g_{01})$, are pointwise proportional.

After possibly shrinking $U$ and interchanging $F$ and $G$, we may assume
that either the linear part of $F$ is nowhere zero or both linear parts
vanish identically. In the former case, write
$(g_{10},g_{01})=\alpha(z, \bar z)(f_{10},f_{01})$. The coefficient $\alpha$ is a real $C^1$ function, since the integrals are real. By \eqref{eq:lowest_coefficients},
$dg_{00}=\alpha\,df_{00}$ and $df_{00}\ne0$. Hence, locally,
$g_{00}=\Psi(f_{00})$ for a $C^1$ function $\Psi$ of one variable.

We now show that $\Psi$ is automatically $C^\infty$ as a function
of one real variable. Since $f_{01}=\overline{f_{10}}$, we have
$f_{10}\ne0$. The equations for the pure powers of $p$ give
\[
 \mathcal D f_{j0}=(j+1)f_{j+1,0},\qquad
 \mathcal D g_{j0}=(j+1)g_{j+1,0},\qquad
 \mathcal D=(ib\lambda)^{-1}\partial_{\bar z}.
\]
Assume that $\Psi$ is of class $C^k$, $k\geq1$. Applying $\mathcal D$ successively
$k$ times to $g_{00}=\Psi(f_{00})$ and using these identities at each
step, we obtain
\[
 k!g_{k0}=\Psi^{(k)}(f_{00})f_{10}^{\,k}+R_k,
\]
where $R_k$ is a polynomial in the coefficients of $F$ and the
derivatives of $\Psi$ of orders less than $k$ evaluated at $f_{00}$.
At each step we replace $\mathcal D f_{j0}$ and $\mathcal D g_{j0}$
by the expressions above, so that only first derivatives of the
coefficients are taken. Thus $R_k$ is of class $C^1$. As $f_{10}\ne0$, the same is
true of $\Psi^{(k)}(f_{00})$. Composing with a local $C^1$ section
of the submersion $f_{00}$, we see that $\Psi^{(k)}$ is of class $C^1$.
This proves the claim by induction.

If both linear parts vanish identically, \eqref{eq:lowest_coefficients}
and the analogous equations for $G$ imply that $f_{00}$ and $g_{00}$
are constant. In this case
we take
$\Psi$ to be the constant function equal to $g_{00}$.
In either case, considering $\Psi(F)$ as the formal series defined in \eqref{eq:formal_series}, the formal integral $Q=G-\Psi(F)$ has zero constant term.
We claim that any formal integral
$Q=\sum_{i,j\geq 0}q_{ij}p^i\bar p^j$
with $q_{00}=0$ is divisible by $H$ in the ring of series with nonnegative exponents of $p$ and $\bar{p}$.
Indeed, equating the coefficients of $p^k$ and $\bar p^k$
in \eqref{eq:poisson} to zero yields, for $k\geq 1$,
\(
(q_{(k-1)0})_{\bar z}-ikb\lambda q_{k0}=0,
\
(q_{0(k-1)})_z+ikb\lambda q_{0k}=0.
\)
Since $b\ne 0$ and $q_{00}=0$, induction on $k$ gives
$q_{k0}=q_{0k}=0$ for all $k$.
Thus $Q$ is divisible by $p\bar p$, and therefore by $H$.
The quotient $Q/H$ is again a formal integral, since
\[
0=\{H,Q\}=H\{H,Q/H\}. 
\]
Multiplication by $H$  shifts both momentum exponents up by one and multiplies each coefficient by $1/\lambda$.
Since $\Psi$ is $C^\infty$, the coefficients of $Q/H$ are again of class $C^2$.

We now use the differential form
\(
\Omega_0:=dF\wedge dG\wedge dH,
\)
whose coefficients are formal power series in the momenta.
By formal independence, in some component of $\Omega_0$ the
coefficient of a monomial $p^r\bar p^s$ does not vanish identically
on $U$. Put $N=r+s$. Shrinking $U$ once more, we may assume that
this coefficient is nowhere zero on $U$.
Replacing $G$ by the formal integral
\[
G^*:=\frac{G-\Psi(F)}{H},
\]
we obtain, by differentiating $G=\Psi(F)+HG^*$,
\begin{equation}\label{eq:division}
dF\wedge dG\wedge dH
=H\,dF\wedge dG^*\wedge dH.
\end{equation}
The terms $d\Psi(F)=\Psi'(F) dF$ and $G^* dH$ disappear from the wedge product.

We can now repeat the argument above with the formal
integrals $F,G^*$, possibly interchanging them and
shrinking the neighbourhood where we work.
After $k$ iterations, we obtain
$
\Omega_0=\pm H^k\Omega_k$
on a nonempty open subset of $U$, where $\Omega_k$
is a differential form with formal power series
coefficients.

Since $H$ is homogeneous of degree two in the momenta and $\Omega_k$ has only nonnegative momentum powers,   $\Omega_0$  has no terms of degree below $2k$. As $k$ can be chosen arbitrarily, $\Omega_0=0$ which gives us a contradiction and proves that $b$ is constant in the Riemannian case. 

In Lorentzian signature the proof is analogous:
we use positively oriented light-like coordinates $x,y$
in which
\[
g=2\lambda(x,y)\,dx\,dy,\qquad
H=\frac{p_xp_y}{\lambda(x,y)},\qquad
B=b(x,y)\lambda(x,y)\,dx\wedge dy,
\]
where we may assume $\lambda>0$.
All the above calculations remain valid upon replacing
$(z,\bar z,p,\bar p,ib)$ by $(x,y,p_x,p_y,b)$.
The coefficients of the formal integrals are now real.

In proving the smoothness of $\Psi$ we use $\mathcal D=(b\lambda)^{-1}\partial_y$
if $f_{10}\ne0$. If $f_{01}\ne0$, we may instead use
$\mathcal D=-(b\lambda)^{-1}\partial_x$ and the equations for the pure powers
of $p_y$, after shrinking $U$ if necessary.

Thus, $b$ is a nonzero constant. We now prove that the
Gaussian curvature $K$ of $g$ is constant.

Put $(x,y,\kappa)=(z,\bar z,\mathrm{i}b)$ in the Riemannian case.
In the Lorentzian case let $x,y$ be the light-like coordinates and put $\kappa=b$. Denote the corresponding
momenta by $p_1,p_2$ and put $\ell=\log\lambda$. In both cases
\(
 K=-\frac{1}{\lambda}\ell_{xy}.
\)
Let $F=\sum_{i,j\geq0} f_{ij}p_1^i p_2^j$ be any real formal
integral with $C^2$ coefficients in these coordinates. Equating the coefficient of $p_1^i p_2^j$ in
\eqref{eq:poisson} to zero, we obtain
\begin{equation}\label{eq:k-recursion}
 \kappa\lambda(i-j)f_{ij}
 =(\partial_y+j\ell_y)f_{i-1,j}
  +(\partial_x+i\ell_x)f_{i,j-1},
\end{equation}
where a coefficient with a negative index is understood to be zero.
Set $u=f_{10}$ and $v=f_{01}$. We shall show that
\begin{equation}\label{eq:k-linear}
 uK_x+vK_y=0.
\end{equation}

The terms of degree two in \eqref{eq:poisson} give
\begin{equation}\label{eq:k-quadratic}
 (\lambda u)_x+(\lambda v)_y=0,\qquad
 2\kappa\lambda f_{20}=u_y,\qquad
 2\kappa\lambda f_{02}=-v_x.
\end{equation}
Put
\[
 D=\frac{(\lambda u)_x}{\lambda}
   =-\frac{(\lambda v)_y}{\lambda},\qquad
 S=2\kappa\lambda f_{11}+D.
\]
Applying \eqref{eq:k-recursion} to $p_1^2p_2$ and $p_1p_2^2$ and
substituting $f_{20}$ and $f_{02}$ from \eqref{eq:k-quadratic},
we obtain
\begin{equation}\label{eq:k-cubic}
\begin{aligned}
 2\kappa^2\lambda^2 f_{21}
 &=2\kappa(\lambda f_{11})_y+\frac{1}{\lambda}(\lambda u_y)_x
   =S_y+\lambda Ku,\\
 2\kappa^2\lambda^2 f_{12}
 &=-2\kappa(\lambda f_{11})_x+\frac{1}{\lambda}(\lambda v_x)_y
   =-S_x+\lambda Kv.
\end{aligned}
\end{equation}
Indeed, $D=u_x+\ell_xu=-v_y-\ell_yv$, so that
\[
 \frac{1}{\lambda}(\lambda u_y)_x=D_y-\ell_{xy}u,\qquad
 \frac{1}{\lambda}(\lambda v_x)_y=-D_x-\ell_{xy}v.
\]

Note that $K$ is of class $C^1$, since the original metric is of
class $C^3$. Equation  \eqref{eq:k-cubic} shows that both $S_x$ and
$S_y$ are of class $C^1$. In particular, $S_{xy}=S_{yx}$.

Finally, consider the coefficient of $p_1^2p_2^2$.
For $i=j=2$ the left-hand side of \eqref{eq:k-recursion} vanishes. Multiplying the resulting equation by $2\kappa^2\lambda^2$
and using \eqref{eq:k-cubic} and \eqref{eq:k-quadratic}, we obtain
\[
 0=2\kappa^2\big((\lambda^2 f_{21})_x+(\lambda^2 f_{12})_y\big)\\
  =(\lambda Ku)_x+(\lambda Kv)_y
   =\lambda(uK_x+vK_y).
\]
This proves \eqref{eq:k-linear}.

Suppose that $K$ is not constant. Then there exists a nonempty
open set on which $dK\ne0$. By \eqref{eq:k-linear}, the linear part
of every real formal integral takes values in the one-dimensional
kernel of $dK$. Hence the linear parts of any two such integrals
are pointwise proportional. As in the first part of the proof,
we may therefore replace $G$ by $(G-\Psi(F))/H$, interchanging
$F,G$ and shrinking the open set if necessary. The quotient is
again a formal integral with $C^2$ coefficients, so \eqref{eq:k-linear}
applies to it as well.
Iteration of \eqref{eq:division} now contradicts formal independence
exactly as in the first part of the proof. Thus $K$ is constant.
This completes the proof of Theorem~\ref{thm:formal}.\hfill$\square$

\section{A locally superintegrable magnetic geodesic flow
with nonconstant curvature and nonclosed trajectories}\label{sec:example}

In this section, we provide an example of a locally superintegrable magnetic geodesic flow with nonconstant Gaussian curvature in 
a nonzero magnetic field. On an open region, the flow has an additional first integral linear in the momenta and an independent smooth nonpolynomial integral. In the Riemannian model, typical trajectories are nonclosed at arbitrarily small positive energies.

Consider the metric  given by 
$
    g = (1 + c x^2)(dx^2 + \sigma\, dy^2),
$
where $c>0$ and $\sigma \in \{+1, -1\}$ are constant parameters, and let the magnetic $2$-form be $B= -dx \wedge dy$ on $\mathbb{R}^2$. 
The metric is Riemannian for $\sigma=1$ and Lorentzian for $\sigma=-1$. The Hamiltonian of the corresponding magnetic geodesic flow is
$$
    H = \frac{p_x^2 + \sigma\, p_y^2}{2(1+c x^2)},
$$
and, since $y$ is an ignorable coordinate, the momentum associated with translation in $y$
$$
    L = p_y + x
$$
commutes with $H$ with respect to the magnetic Poisson bracket. From here on, we work on the open subset $\{\sigma-2cH>0\}$ of $T^*\mathbb{R}^2$. By  direct calculation we see that  
$
    \{F,H\}=\{G,H\}=0
$
for
$$
    F := \frac{\sigma p_y+2cHx}{\omega}\cos\varphi
    + p_x\sin\varphi,
    \qquad
    G := \frac{\sigma p_y+2cHx}{\omega}\sin\varphi
    - p_x\cos\varphi,
$$
where
$$
    \omega := \sqrt{\sigma-2cH},
    \qquad
    \varphi := -\frac{\omega(\sigma\omega^2y-p_x)}{2cHL}.
$$
Hence, $F$ and $G$ are first integrals on the open set where $HL\neq 0$. Note that the functions
\[
\widetilde F= \exp\left( -\frac{1}{H}-\frac{1}{L^2} \right) F,
\qquad
\widetilde G= \exp\left( -\frac{1}{H}-\frac{1}{L^2} \right)G
\]
extend by zero across $HL=0$ to smooth first integrals on this region. The functional dependence among $H$, $L$, $F$, and $G$ is reflected in the following polynomial  relation:
$$
    (\sigma-2cH)(F^2+G^2-2H)
    = 2\sigma cHL^2.
$$
The magnetic Poisson brackets among the additional first integrals are
$$
    \{L,F\}=\frac{\sigma\omega^3}{2cHL}G,
    \qquad
    \{L,G\}=-\frac{\sigma\omega^3}{2cHL}F,
    \qquad
    \{F,G\}=-\omega.
$$
These relations imply that, at generic points, at least one of the first integrals $F$ and $G$ is functionally independent of $H$ and $L$. Hence, the magnetic geodesic flow is locally superintegrable. The Gaussian curvature of this metric is
$$
    K = \frac{c(cx^2-1)}{(1+cx^2)^3}.
$$
By Theorem~\ref{thm:main}, the system does not admit a third first integral that is both polynomial in the momenta and functionally independent of $H$ and $L$ on a dense open subset of $T^*\mathbb{R}^2$. In the Riemannian case, $\widetilde{F}$ and $\widetilde{G}$ have zero Taylor series in the momenta at the zero section. In the Lorentzian case, their domain lies in $H < -1/(2c)$.

\medskip\noindent\textbf{Closed and nonclosed trajectories.}
In the chosen domain, $\omega$ is real and positive. Fix a nonzero energy level
$$
    H = E < \frac{\sigma}{2c}.
$$
Thus, $0<E<1/(2c)$ in the Riemannian case and $E<-1/(2c)$ in the Lorentzian case. Introduce the time reparameterisation
$$
    \frac{ds}{dt} = \frac{1}{1+c x^2}.
$$
The Hamilton equations then reduce to the following system:
$$
    x''(s)+(\sigma-2cE)x(s)=\sigma L,
    \qquad
    y'(s)=\sigma(L-x(s)).
$$
Integrating, we obtain
$$
    x(s) = \frac{\sigma L}{\omega^2} + A\cos(\omega s + \omega_0),
    \qquad
    y(s) = y_0 - \frac{2\sigma cEL}{\omega^2}s - \frac{\sigma A}{\omega}\sin(\omega s + \omega_0),
$$
where $\omega_0$ is a constant phase and $y_0$ is an integration constant. The energy constraint determines the amplitude:
\begin{equation}\label{eq:amplitude}
    A^2 = \frac{2E(\sigma-2cE+\sigma cL^2)}
    {(\sigma-2cE)^2}.
\end{equation}
During the time interval $T_s=2\pi/\omega$, corresponding
to one oscillation for $A \neq 0$, the displacement in the
$y$-direction is
\begin{equation}\label{eq:y-drift}
    \Delta y = -\frac{4\pi\sigma cEL}
    {(\sigma-2cE)^{3/2}}.
\end{equation}

\begin{figure}
    \centering
    \includegraphics[width=0.8\linewidth]{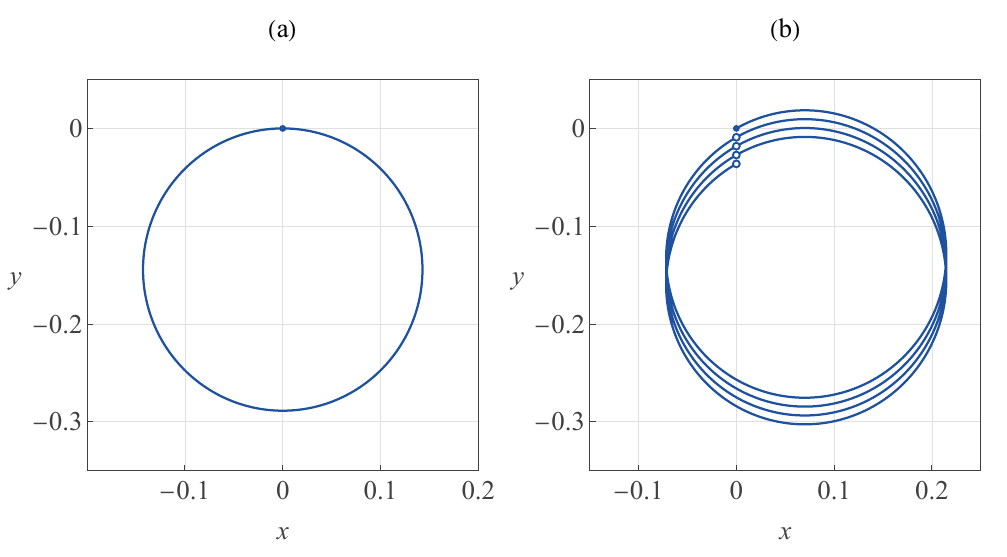}
    \caption{Magnetic geodesics at $H=0.01$ in the Riemannian model with $c=1$. Both start at~$(0,0)$. (a) Closed orbit for $L=0$. (b) Four oscillations for $L=0.07$. Open circles mark the position after each $x$-oscillation in~(b).}
    \label{fig:1}
\end{figure}

For $A \neq 0$, the pair $(x,p_x)$, with $p_x = x'(s)$, returns to its initial value only after an integer number $n > 0$ of oscillations. The displacement in $y$ is then $n \Delta y$, so on the plane the trajectory is closed if and only if $L=0$.

In the Lorentzian case, since $E<-1/(2c)$, the amplitude~\eqref{eq:amplitude} is real if and only if
$$
    L^2\geq-\frac{1+2cE}{c},
$$
so $L$ cannot vanish. The case $A=0$ also gives nonclosed trajectories, since then 
$$
    y'(s) = -2 \sigma c E L / \omega^2 \neq 0.
$$

In the Riemannian case,~\eqref{eq:amplitude} gives $A^2 > 0$ for every $L$ at each $0<E<1/(2c)$. If $L=0$, the linear term in $y(s)$ vanishes, and the trajectories are closed ellipses:
$$
    x^2+(1-2cE)(y-y_0)^2=\frac{2E}{1-2cE}.
$$
For a nonclosed trajectory at each such energy, take the initial data 
$$
    (x,y,p_x,p_y)=(0,0,\sqrt{7E}/2,\sqrt{E}/2).
$$
These data give $H=E$ and $L=\sqrt{E}/2$, so the explicit first integrals are defined along the trajectory. The formulae for $x(s)$ and $y(s)$ show that the first oscillation stays within $O(\sqrt{E})$ of the origin as $E \to 0^+$. By~\eqref{eq:y-drift}, its displacement in $y$ is $-2\pi c E^{3/2} / (1-2cE)^{3/2} \neq 0$. At $c=1$ and $E=0.01$, Figure~\ref{fig:1} shows a closed orbit for $L=0$ and a drift of $\Delta y=-\sqrt{2}\pi/490$ per oscillation for $L=0.07$.

Note that, in the model with periodic coordinate $y$,
the additional first integrals $F$ and $G$ are in general
only locally defined: they need not be invariant under
the translation $y\mapsto y+2\pi$.
Indeed, on regular common levels of $(H, L)$ for which $\Delta y/(2\pi)$ is irrational, the magnetic trajectories
are dense in the corresponding invariant two-dimensional
tori. Any continuous globally defined first integral is
therefore constant on these tori. At fixed $E$, the drift ratio $\Delta y / (2\pi)$ varies linearly with $L$ with nonzero slope, so the irrational tori are dense in the regular oscillatory region. Thus, in this model, one should distinguish local superintegrability from
global superintegrability.

\subsubsection*{Acknowledgements and declaration on the use of generative AI.}
V.\,M.\ and S.\,S.\ were supported by the DFG project 529233771.   V.\,M.\ and G.\,P.\ were supported by the ARC Discovery Programme DP210100951. The work was carried out at Friedrich-Schiller-University Jena; G.\,P.\ thanks FSU for hospitality. 

The main ideas of the proof are due to the authors, who take full responsibility for the final text. ChatGPT (GPT-6.3 Astra) was used to create the first draft of the manuscript. Claude Opus 5.5 was used to produce a first draft of the example in Section \ref{sec:example}. Both drafts were later discussed and substantially rewritten by the authors.

\printbibliography

\end{document}